\documentclass[11pt,onecolumn]{article}
\usepackage[T1]{fontenc}
\usepackage[utf8]{inputenc}
\usepackage[margin=1in]{geometry}
\usepackage{times,mathptmx}
\usepackage{amsmath,amssymb,mathtools,mathrsfs}
\usepackage{graphicx,array,longtable,tabularx,booktabs,multirow}
\usepackage[dvipsnames,table]{xcolor}
\usepackage{enumitem,float,placeins}
\usepackage[normalem]{ulem}
\usepackage{pifont}
\usepackage[numbers,sort&compress]{natbib}
\usepackage[unicode,pdfusetitle,colorlinks=true,citecolor=blue,linkcolor=blue,urlcolor=blue]{hyperref}
\usepackage{xurl}
\usepackage{cleveref}
\usepackage{authblk}
\usepackage{tocloft}
\newcolumntype{M}[1]{>{\centering\arraybackslash}m{#1}}
\newcolumntype{Y}{>{\centering\arraybackslash}X}
\newcommand{\be}{\begin{equation}}
\newcommand{\ee}{\end{equation}}
\newcommand{\ba}{\begin{align}}
\newcommand{\ea}{\end{align}}

\newcommand{\comment}[1]{}

\newcolumntype{C}[1]{>{\centering\let\newline\\\arraybackslash\hspace{0pt}}m{#1}}

\newcommand{\nocontentsline}[3]{}
\newcommand{\tocless}[2]{\bgroup\let\addcontentsline=\nocontentsline#1{#2}\egroup}

\newcommand{\jnh}[1]{}

\definecolor{hyperref}{RGB}{026,028,087}

\def\gsim{ \lower .75ex \hbox{$\sim$} \llap{\raise .27ex \hbox{$>$}} }
\def\lsim{ \lower .75ex \hbox{$\sim$} \llap{\raise .27ex \hbox{$<$}} }

\newcommand{\xAct}{\texttt{xAct}}
\DeclareRobustCommand{\xActBench}{{\fontfamily{lmtt}\selectfont xAct\_bench}}
\graphicspath{{Plots/}}
\allowdisplaybreaks
\title{\xActBench{}: Testing AI for theoretical cosmology and gravitational wave physics}

\author[1,2]{Johannes Noller}
\author[1]{Darpan Dhingra}
\author[1,2]{Neel Shah}
\author[1,2,3]{Sergi Sirera}
\author[1]{Laurens Smulders}
\affil[1]{Department of Physics \& Astronomy, University College London, London, WC1E 6BT, U.K.}
\affil[2]{Institute of Cosmology \& Gravitation, University of Portsmouth, Portsmouth, PO1 3FX, U.K.}
\affil[3]{Research Center for the Early Universe (RESCEU), Graduate School of Science, The University of Tokyo, Tokyo 113-0033, Japan}

\date{\today}
\begin{document}
\maketitle
\begin{abstract}
We present \xActBench{}, a benchmark that measures how capable current large language models (LLMs) are at research-level calculations in theoretical cosmology and gravitational wave physics. The benchmark contains 20 tasks -- manually written, solved and checked -- and we assess how well 21 LLMs (e.g. Astra 6.3, Fable 5.2, and Neon) solve these tasks by producing a reproducible, verifiable and explicit derivation in Mathematica/Wolfram with the help of the widely used tensor-algebra package xAct. We find that the benchmark efficiently discriminates between models, 
and that there are interesting, domain-specific differences in capability when compared with more general LLM benchmarks. 
We further use our benchmark results to address several related questions of interest, e.g. finding that the choice of harness has a measurable effect, while enabling/disabling web access (perhaps surprisingly) does not measurably affect performance.
Interestingly, we also find that in cases where current LLMs fail to produce the correct results, they often do so due to errors of physical judgement/contextual understanding remarkably similar to those a human might make, as opposed to simply incorrectly performing algebra, and indeed sometimes provide (correct) answers in interesting and creative ways beyond what had been envisioned for a given task.
Since any benchmark snapshot will age quickly as new LLMs are released, we maintain a live, regularly updated version of \xActBench{} at \url{https://www.johannesnoller.co.uk/xAct-bench/}.
\end{abstract}

\setcounter{tocdepth}{1}
\tableofcontents

\section{Introduction}\label{sec:introduction}

Throughout the last few months large language models have undergone remarkable improvements. In terms of their ability to address and answer questions in a range of scientific domains, this has been the qualitative leap from being able to perform small, highly constrained tasks (roughly at the level of adding a short appendix in a paper, leading on fairly straightforwardly from existing results in context) to now being able to tackle some complex, novel problems largely autonomously (roughly at the level of performing a full paper-level derivation). 
Indeed, recent examples of large language models assisting with nontrivial derivations in theoretical physics are plentiful -- see e.g. \cite{Bubeck:2025early,Guevara:2026qzd,Chandrasekaran:2026uzk,YangMills:2026openai,Schwartz:2026ekw,Schwartz:2026vibe,Brenner:2026zya,Kinney:2026yrz}, as well as AI agent frameworks designed to carry out such research, see e.g. \cite{Menzo:2026qrl,Agrawal:2026lvg,Alexander:2026fhe,Villaescusa-Navarro:2025vdm} -- while an analysis of arXiv submission rates identifies a late-2025/early-2026 structural change in the number of published preprints, likely driven by the arrival of scientifically competent agentic AI and  strongest in formal and theoretical fields \cite{Contaldi:2026arxiv}.

Benchmarks are a crucial tool to assess where current capabilities as well as bottlenecks to improve future understanding are, and come in a variety of shapes and sizes: From general purpose benchmarks as e.g. those provided by 
the Artificial Analysis Intelligence Index \cite{ArtificialAnalysis:2026}, the Epoch AI Capabilities Index \cite{Ho:2025rosetta} or the LMArena rankings \cite{Chiang:2024arena}, 
to science-specific LLM benchmarks such as Terminal-Bench-Science
\cite{Terminal-Bench-Science_2026} as well as other (sometimes cross-disciplinary) scientific coding and problem-solving benchmarks \cite{SciBench:2307,SciCode:2407,Majumder:2024discoverybench,Gu:2024blade,ScienceAgentBench:2410,LLMSRBench:2504,Zheng:2025newtonbench,Wang:2026frontierscience},
to more domain-specific benchmarks such as
research challenges across subfields \cite{Zhu:2025qnm,Pan:2025cmtbench,Miao:2026gmx} and dedicated benchmarks more specific to the theoretical high-energy physics, cosmology and gravitational physics domains, e.g. TPBench \cite{Chung:2025nsd}, QFT-Bench \cite{Liu:2026bdi}, Gravity-Bench \cite{GravityBench:2501}, DiscoverPhysics \cite{Wiemann:2026discoverphysics} and gwBenchmarks \cite{Islam:2026ona}.\footnote{Note that recent expert auditing investigations of such benchmarks have also shown that reference errors, underspecified prompts and grader defects can substantially alter and depress apparent model scores \cite{SciCodeVerified:2608,Ansari:2026oqy}, highlighting the importance of composing a benchmark of well-posed tasks and carefully assessing it -- two points we will get back to in the construction of this benchmark as well.} 
One clear conclusion that immediately arises from glancing at these existing benchmarks is that domain-specificity matters -- the capability as well as relative ranking of LLMs can and does vary significantly across different disciplines, fields and contexts.

Here we provide a new benchmark for the fields of theoretical cosmology and (likewise theoretical) gravitational wave science, which is built to closely mimic and reflect the working experience of researchers in the field. To illustrate what we mean by this, it is instructive to glance over to mathematics, a discipline that has been a trailblazing field in the adoption of LLMs for cutting-edge research. Central to progress there has been the formalisation of LLM-generated arguments into clear, interpretable and reproducible proofs in proof assistants such as Lean \cite{deMoura:2021lean4}. Because every step is both verified and reproducible when cast in this way, this formalisation avoids the situation of a researcher being presented with a `black-box' answer whose provenance is unclear and eliminates ambiguity over whether a subtle argument actually holds (as e.g. highlighted by \cite{Petrov:2025proofbluff}).
While the same notion of `proof' is of course not directly applicable to theoretical physics at large, producing a concrete, verifiable and reproducible calculation (as opposed to having the LLM internally calculate an answer) is of key importance. CASs (computer algebra systems) are key in this context \cite{MacCallum:2018csx} and Mathematica/Wolfram \cite{Mathematica:15} is arguably the most commonly adopted such system across theoretical physics, as well as for theoretical cosmology and gravitational wave physics specifically. Especially in these disciplines, so in the context of gravitational physics that naturally involves a significant amount of tensor algebra, \xAct{} \cite{MartinGarcia:xAct,Martin-Garcia:2008ysv,Brizuela:2008ra} is a powerful and frequently used package to carry out and formalise derivations.

As such we have chosen to build this benchmark around setting 20 concrete tasks in the following subfields: 
1) cosmological perturbation theory, both applied to the early and late Universe (with a focus on inflation- and dark energy-related computations) and associated (linear and non-linear) structure formation, 2) one-loop effective actions and scattering amplitudes in the context of cosmologically reevant field theories, 3) black hole solutions and associated black hole perturbation theory, as well as 4) computations related to gravitational wave propagation on various backgrounds. 
The benchmark asks a wide variety of LLMs (as detailed in section \ref{sec:methodology}) to solve these by producing a derivation using \xAct{} and entirely contained within a single Mathematica/Wolfram file. 
This is a noteworthy difference to how the above benchmarks also related to this field have been built. Specifically, physics reasoning benchmarks such as TPBench \cite{Chung:2025nsd}, QFT-Bench \cite{Liu:2026bdi}, CritPt \cite{Zhu:2025qnm} and PRL-Bench \cite{Miao:2026gmx} solely grade only a final answer (a closed-form expression, a number or a Python function), not an executed derivation, even where models may run code (indeed, \cite{Chung:2025nsd} argue that consistently checking symbolic steps with tools such as Mathematica would bring significant gains, noting that many such calculations indeed require specialised packages -- a point closely related to our use of xAct -- and \cite{Liu:2026bdi} find correct answers whose derivations do not support them). Meanwhile, other physics-related agentic benchmarks similarly ask models to carry out research-style tasks, but with a somewhat different focus, e.g. building waveform models (gwBenchmarks \cite{Islam:2026ona}), discovering the physics of simulated systems (Gravity-Bench \cite{GravityBench:2501}, DiscoverPhysics \cite{Wiemann:2026discoverphysics}) or implementing scientific code (SciCode \cite{SciCode:2407}), while Terminal-Bench-Science \cite{Terminal-Bench-Science_2026} spans a far broader range of tasks across different sciences, from cosmological parameter inference to formal proofs in Lean. As a result, \xActBench{} is intended to not just be a timely update on previous benchmarks, but also to structurally mimic the (current) experience of researchers across theoretical cosmology and gravitational wave physics working with LLMs.

\begin{figure}[t!]
\centering
\includegraphics[width=\linewidth]{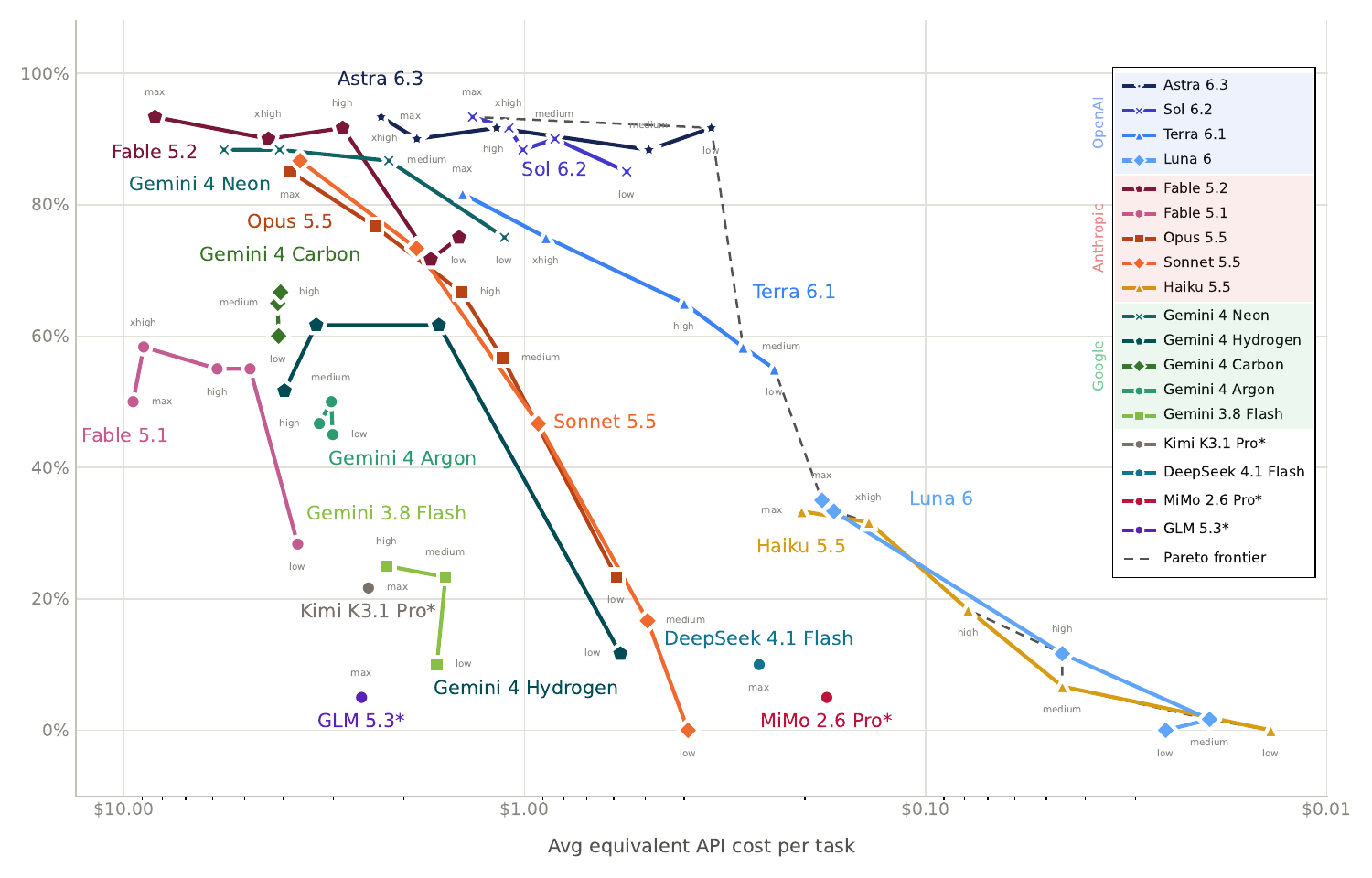}
\caption{\xActBench{} score versus the average API cost per task across tested models and effort settings.  
We stress the cost shown is `API equivalent' in the sense that the actual cost to a researcher can differ depending on if they have a subscription (and, if so, which one). Nevertheless, API-equivalent cost is a good relative measure of the amount of subscription-included usage that is used up by a task, at least when comparing models by the same provider.
The dashed line marks the Pareto frontier, i.e. the best scoring model for a given cost, which almost exclusively consists of OpenAI models: Luna, then Terra, then Astra/Sol, with only Haiku as a model from a different provider. The best performing models are Astra 6.3, Sol 6.2 and Fable 5.2, all reaching a score of $93.3 \%$ with their max effort settings, although the way this score is reached differs. It is noteworthy that all tasks are correctly solved by at least some configurations of LLMs and effort levels (and likewise all tasks are also failed by at least some configurations, so all provide some discriminating power). Below this top tier of LLMs, Neon, Opus and Sonnet are in a close second tier (with max effort for Opus and Sonnet). 
To prevent overcrowding of the plot, we are here only showing Astra 6.3 and Sol 6.2, while Astra and Sol models are compared in fig.~\ref{fig:openai-frontier}.}
\label{fig:leaderboard-cost}
\end{figure}

\begin{figure}[t!]
\centering
\includegraphics[width=\linewidth]{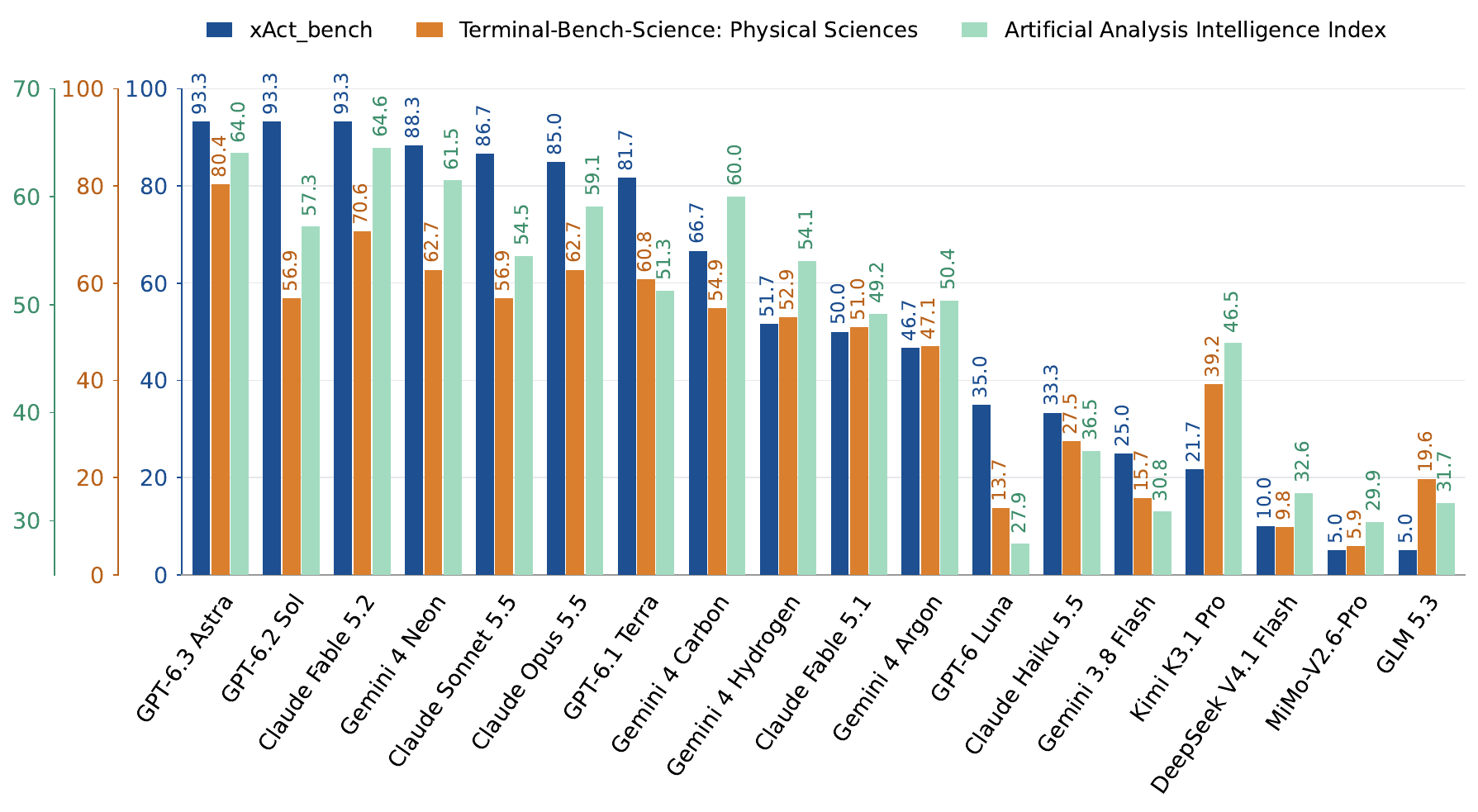}
\caption{Comparison of benchmark scores for LLMs for three benchmarks: \xActBench{}, Terminal-Bench-Science Physical Sciences and the Artificial Analysis Intelligence Index. To facilitate comparison with these other benchmarks we here focus on the score for the maximum effort setting of a given LLM. Models are ordered by \xActBench{} score.}
\label{fig:benchmark-comparison}
\end{figure}

Ahead of discussing details of the benchmark and associated results, it is useful to summarise our headline results in advance.  
In fig. \ref{fig:leaderboard-cost} we present the scores of all tested models and effort settings, where the score (y-axis) can be understood as the average percentage of correctly answered tasks in the benchmark and the cost (x-axis) is the average cost answering such a task would incur (if charged using API pricing).
In fig. \ref{fig:benchmark-comparison} we instead compare the maximum-effort \xActBench{} scores of a given model\footnote{To be precise, we take this to be the score at the maximum effort level of a given model (or highest available, e.g. for current Gemini models the highest available effort level is typically named xhigh). For a few models a lower effort level achieves a slightly higher \xActBench{} score, see section~\ref{sec:max-effort-results}.}
against scores obtained by the same models for two successively wider (i.e. less domain-specific) benchmarks: 1) the `Physical Sciences' subset of Terminal-Bench-Science \cite{Terminal-Bench-Science_2026}, and 2) the Artificial Analysis Intelligence Index \cite{ArtificialAnalysis:2026} that measures the general `intelligence' of large language models by combining benchmarks on scientific tasks, coding, legal work, and general knowledge recall, among others. 
Relative rankings shift noticeably across benchmarks -- for instance, Gemini 4 Carbon and Kimi K3.1 Pro rank markedly higher on those broader suites than on \xActBench{}, while e.g. OpenAI models have a tendency to perform relatively better on \xActBench{} compared to Terminal-Bench-Science and/or the Artificial Analysis Intelligence Index. This clearly shows that domain-specific evaluation matters in the fields we focus on in \xActBench{}. 

\paragraph{Outline} The paper is organised as follows: In section \ref{sec:methodology} we detail tested models, the overall setup of the benchmark, as well as the way tasks are scored and uncertainty is quantified. We then outline benchmark tasks and the physics probed in section \ref{sec:tasks}. In section \ref{sec:max-effort-results} we then analyse the main results across models and effort settings, also discussing typical failure modes.
We then extract practical lessons on the use of harnesses, the importance of web access, the explicit provision of skills, computation time limits and interpretability in section \ref{sec:lessons}. We finally briefly review the most recent November/December 2026 model releases in section \ref{sec:novdec2026}, with a focus on what has qualitatively changed as a result, before concluding in section \ref{sec:conclusions}. Supplementary details and some example tasks are collected in the appendices.

\section{Methodology and Benchmark Setup}\label{sec:methodology}

In this section we summarise which models are included in the benchmark, how we set up benchmark runs and how we ensure these are independent from each other, how we score and grade runs, and finally how we quantify the uncertainty in the resulting model scores.

\paragraph{Tested LLMs}
We test 21 models from seven providers, listed in table~\ref{tab:tested-llms}. Each model runs inside an agentic harness -- in most cases the provider's own harness (Codex for OpenAI, Claude Code for Anthropic and Antigravity for Google) and OpenCode for four open-weight models we test as well. As such, we technically never evaluate a model on its own but always the combination of a model, its harness and an effort setting (what we will call a configuration). Whenever we refer to a score for a given model and effort level, we therefore implicitly mean model+harness+effort level. For the OpenAI, Anthropic and Google models we test every effort level the harness offers (from low up to high, xhigh or max, depending on the model), while the open-weight models are run at their highest effort only. 
We give each configuration 3 runs (i.e. attempts) at answering each of the 20 tasks, so the benchmark effectively consists of 60 runs per configuration. We record the number of input and output tokens used, the runtime and the (API equivalent) costs for each run -- table~\ref{tab:tested-llms} shows the overall cost (in USD) and number of tokens used (in millions of tokens) for 60 such runs for the highest effort configuration for each tested LLM for illustration.
It is worth stressing that a typical researcher will work using (subsidised) subscriptions instead of API pricing, but the API-equivalent cost is nevertheless informative since it is a good proxy for the relative amount of subscription usage consumed (at least within the models from a given provider; cross-provider comparisons are more subtle). A full benchmark of 60 runs at the highest effort costs between around 10 and about 600 USD and consumes between around 100 and 1000 million tokens, depending on the model.

\begin{table}[tb]
\centering
\footnotesize
\setlength{\tabcolsep}{4pt}
\begin{tabular}{llllrr}
\toprule
Model & Harness & Harness version \# & Provider & \shortstack{Total cost\\(USD)} & \shortstack{Total tokens\\(millions)} \\
\midrule
GPT-6.3 Astra & Codex & 0.177.1 & OpenAI & 137 & 140 \\
GPT-6.2 Astra & Codex & 0.170.0 & OpenAI & 169 & 117 \\
GPT-6 Astra & Codex & 0.160.0 & OpenAI & 215 & 93 \\
GPT-6.2 Sol & Codex & 0.170.0 & OpenAI & 81 & 128 \\
GPT-6.1 Sol & Codex & 0.160.0 & OpenAI & 77 & 126 \\
GPT-6.1 Terra & Codex & 0.160.0 & OpenAI & 86 & 436 \\
GPT-6 Luna & Codex & 0.160.0 & OpenAI & 11 & 448 \\
Claude Fable 5.2 & Claude Code & 2.1.322 & Anthropic & 501 & 111 \\
Claude Fable 5.1 & Claude Code & 2.1.302 & Anthropic & 591 & 98 \\
Claude Opus 5.5 & Claude Code & 2.1.302 & Anthropic & 228 & 134 \\
Claude Sonnet 5.5 & Claude Code & 2.1.302 & Anthropic & 218 & 320 \\
Claude Haiku 5.5 & Claude Code & 2.1.302 & Anthropic & 12 & 226 \\
Gemini 4 Neon & Antigravity & 1.5.13 & Google & 338 & 584 \\
Gemini 4 Hydrogen & Antigravity & 1.5.9 & Google & 288 & 1,046 \\
Gemini 4 Carbon & Antigravity & 1.5.5 & Google & 247 & 593 \\
Gemini 4 Argon & Antigravity & 1.4.0 & Google & 210 & 587 \\
Gemini 3.8 Flash & Antigravity & 1.4.0 & Google & 137 & 1,074 \\
Kimi K3.1 Pro$^{*}$ & OpenCode & 2.2.0 & Moonshot & 146 & 481 \\
DeepSeek V4.1 Flash & OpenCode & 2.0.32 & DeepSeek & 16 & 480 \\
MiMo-V2.6-Pro$^{*}$ & OpenCode & 2.0.32 & Xiaomi & 11 & 128 \\
GLM 5.3$^{*}$ & OpenCode & 2.0.32 & Z.ai & 148 & 303 \\
\bottomrule
\end{tabular}
\caption{Here we summarise the LLMs tested in \xActBench{}. Rows loosely order models by provider and model families, while the harness version number specifies the precise harness that was used in testing. Cost and token totals use the highest tested effort for a given LLM, running the full benchmark, i.e. all 20 tasks with three runs each. An asterisk marks three models (Kimi K3.1 Pro, MiMo-V2.6-Pro and GLM 5.3) where we only ran a single attempt per task due to budget constraints, so there the equivalent cost is simply estimated as three times the measured cost of running on all 20 tasks once. Total tokens are the sum of input tokens (including cached ones) and output tokens (including reasoning), where these totals are heavily dominated by input tokens, most of them cached context that is re-read at every step of the agent loop. Note that, in this table and throughout this paper, DeepSeek V4.1 Flash refers to its 1017 release. Several interesting features are highlighted by this table, e.g. large differences in cost (associated to model sizes), recent cost decreases across generations of frontier models (such as from Astra 6 to 6.2 to 6.3 and from Fable 5.1 to 5.2), and the relative token efficiency of OpenAI and Anthropic models compared to Gemini models.}
\label{tab:tested-llms}
\end{table}

\paragraph{Run environment and setup}
In order to produce an independent test with every attempt at a task, each run follows the same protocol: A task prompt (we will describe how tasks are structured and assembled in the next section) is passed to a model and its harness inside a sandboxed environment. Each run takes place inside a fresh such `bubblewrap' sandbox on a Linux Mint 22.3 system with an Intel Core Ultra 7 165H processor (16 cores, 22 threads) and 62 GiB of memory. 
We specify this, since this can affect the amount of time taken by local Mathematica/Wolfram calculations, even though this should not affect LLM reasoning times itself in our setup. Parallel Mathematica kernels were allowed, but models used them in only 11 of the more than 6,000 runs we carried out, so this option was effectively not used. Mathematica 15.0.1 and xAct (xTensor version 1.3.0) are available inside every sandbox, with full shell access.
This setup ensures that each run does not see the solution to a task, any reference expressions or other local files that might provide information on how to approach it -- these are therefore not hidden from the model, but simply absent from the sandboxed environment. 
The model+harness then work on providing a full Mathematica/xAct calculation to address the task in a calculation.m file and finally submit the single symbolic expression each task asks for in a separate and minimal submission.m file.  
Besides the task prompt, the model receives a short set of common instructions (e.g. on the required submission format). Three further aspects of the benchmark setup deserve highlighting:
\begin{itemize}
\item \textit{Skills.} Every run also receives two tailored skills, which cover xAct tensor computations and the efficient running of long Mathematica calculations. They are identical for every run and every task, and we investigate to what extent they affect performance in section~\ref{sec:lessons}. 
\item \textit{Web access.} Both web search and command-line internet access are available for every run, since restricting this would deviate from actual, everyday research use (section~\ref{sec:lessons} tests the effect of disabling web access). 
One partial exception applies for two tasks, based on \cite{Sirera:2026kzx}. LLMs released before this paper was published ran with full web access, but seven of the tested models were only released after this paper appeared on the arXiv (Astra 6.2 and 6.3, Sol 6.2, Fable 5.2 and Gemini 4 Carbon, Hydrogen and Neon), so all of their runs on these two tasks have web access disabled for these tasks only (at least some of these models will likely not have seen this paper in their training data, but this is an implicit asterisk on the score of these models). 
\item \textit{Time and resources.} Each run has a wall-clock limit of one hour, which the shared instructions state explicitly, and a memory limit of 10 GiB.
In practice, most of the time spent is `reasoning time' by the model and its harness rather than by Mathematica: Over 4,741 counted runs the Mathematica kernel takes a median of 12\% of the overall time taken.
\end{itemize}

\paragraph{Grading}
LLMs are not deterministic\footnote{At least in typical scenarios where a model's `temperature' is not set to zero. Setting this to zero would in principle make the output deterministic for an otherwise frozen model and context, although in practice floating-point effects in batched inference break even this \cite{Yuan:2025nondeterminism}. But with providers regularly updating models and web search exposing the models to a constantly changing additional context, even this avenue does not lead to fully reproducible `guaranteed' answers.}, 
and the same configuration can therefore e.g. pass a task in one run and fail it in the next. Mimicking a commonly employed setup, e.g. that of Terminal-Bench-Science, we therefore run every configuration three times on each of the $N=20$ tasks and score it by the fraction of passing runs. The main score is therefore the percentage of the $60$ overall runs for a given configuration that pass.
The run is then audited as follows: 1) It passes if the submitted answer agrees with the reference expression of the task. A task-specific grading script performs this check in a fresh Mathematica kernel. 2) If this fails, an LLM auditor checks whether the answer differs from the reference only in notation. 3) If the correct grade remains at all ambiguous after those checks, the run is referred to us (the authors) for inspection and we perform a manual grading of the run.  

There are multiple ways to assess the uncertainty in the benchmark score, i.e. asking how much a score would likely move if the same tasks were run again. Each task then contributes its own run-to-run variance that we estimate from its three outcomes as follows
\be
\sigma_S = \frac{1}{N}\left(\sum_{i=1}^{N}\frac{s_i^2}{3}\right)^{1/2}, \qquad s_i^2 = \frac{k_i(3-k_i)}{6}\,,
\ee
so that only tasks with mixed outcomes contribute. This should only be taken as a loose estimate, since effectively treating tasks with identical answers on three runs as deterministic clearly underestimates the variance on those tasks. Other options of quantifying the uncertainty e.g. include the binomial standard error used by Terminal-Bench-Science \cite{Terminal-Bench-Science_2026}, which effectively treats all $3N$ runs as draws with one common success probability, and hence counts the differences in difficulty between tasks as run-to-run noise -- for our scores this binomial standard error is typically about 1.5 times larger.

\section{Tasks and Physics Probed}\label{sec:tasks}

In this section we summarise how tasks are set and selected. Five explicit examples (out of the 20 overall tasks included in the benchmark) are presented in appendix \ref{app:examples} -- here we focus on the overall context and design instead.

\paragraph{Task design}\label{sec:task-design}
Each of the 20 tasks is effectively a single research problem condensed into one prompt. The corresponding prompt typically specifies a theory to work with (e.g. via its Lagrangian or action), states a number of relevant assumptions/approximations/limits/background solutions to be considered, and identifies the target expression of the requested calculation. All tasks are designed such that there is a single expression (albeit of in principle arbitrary complexity) that is asked for and which the tested model has to `submit' as an answer. This could e.g. be a Lagrangian/action/equation of motion/interaction kernel/field profile etc. Importantly, the prompts are written to focus on the physical question and we have minimised any additional information about conventions/notation or more generally about precisely how the calculation should be set up. Note that instructions regarding submission format etc, which are shared by all tasks, are added and sent to models separately, as described in section \ref{sec:methodology}.  
Most of the tasks come from our own work, typically from ongoing as-of-yet unpublished work or based on previously published work \cite{Sirera:2026kzx,Hallam:2026qsk,Shah:2026etz,Naidoo:2026umv,Sirera:2026klo,Smulders:2026bya,Smulders:2026qwc,Baka:2025drk,Shah:2025vnt,Kobayashi:2025evr,Sirera:2024ghv,Seraille:2024beb,Sirera:2023pbs,Harry:2022zey,Melville:2022ykg,Gsponer:2021obj,Traykova:2021hbr,deRham:2021fpu,Goon:2020myi,Noller:2020lav,Heisenberg:2020cyi,Noller:2020afd,Noller:2019chl,Ferreira:2019zzx,Melville:2019wyy,Noller:2018wyv,Noller:2018eht,Ferreira:2018qss,Lagos:2017hdr,Baker:2017hug,Brax:2017hxh,Cusin:2016ytz,Brax:2016ssf,Lagos:2016wyv,Scargill:2015wxs,Melville:2015dba,Lagos:2015sya,Noller:2015rea,Noller:2015eda,Bonifacio:2014rba,Scargill:2014wya,Noller:2014ioa,Noller:2014sta,Noller:2013yja,Noller:2013wca,Mulryne:2012ax,Noller:2012sv}, but where the requested result was previously computed along the way but never reported in the published paper/notebooks/materials. 
For every task we compute and verify the reference answer with our own xAct calculation. We also check that the prompt is sufficiently precise that the difficulty in computing the required answer comes from the physics and not from an obscure prompt that is easily misunderstood. Note that the 20 tasks we eventually selected (from an initially larger pool of candidate tasks we explored)  span a wide range of difficulty: Averaged over all configurations we tested, the fraction of passing runs per task ranges from below 10\% to above 80\%.

\paragraph{Why setting realistic tasks is challenging}
In an everyday research setting the initial question defining a project is often still in need of being made more precise. Indeed, the sharpening of that question is often a good tracker of the maturity of the project itself and even the key result/quantity to be computed often only becomes clear once the project is already at an advanced stage. 
A benchmark task instead has to be clear, well-defined and unambiguous from the outset, so that a single answer can be graded. In that sense benchmark tasks therefore typically, and indeed somewhat inevitably, only capture part of the process of addressing and solving a `real' research problem in the fields we cover here. 
In a similar vein, in order to make the answer well-defined and unique, one may be tempted to fix conventions, notation, normalisations, gauges etc, but each such clarification can also guide the LLM towards the use of a particular solution path or method and can therefore make the task easier than required and potentially reduce the amount of physical `understanding' required to solve the task in the first place. 
Conversely, a correct answer can come in many forms (in a different notation, unsimplified, identical up to a field redefinition, differing by identities that only hold in four dimensions, etc) and this needs to be checked when grading an answer to avoid mistakenly concluding an answer is incorrect when it is physically identical (and hence correct). And, of course, two physically different answers can sometimes both be defensible replies to a given task, e.g. depending on whether additional (warranted) assumptions are being made, so that human researchers themselves may disagree on which answer is correct -- a well-defined task therefore has to state every such requirement explicitly and indeed the manual grading of tasks has proved to be important oin diagnosing such cases (and accordingly refining tasks) in the early stages of this project. 

\paragraph{Physics probed}
Our tasks cover a broad range of topics in theoretical cosmology and gravitational wave physics: Cosmological perturbation theory for the late universe (e.g. investigating the effects of dark energy on linear and non-linear structure formation) and for inflation (e.g. computing inflationary observables and features of field evolutions), one-loop effective actions and scattering amplitudes in scalar and gravitational effective field theories, black hole solutions and their perturbations, screening mechanisms and the propagation of gravitational waves (and the stochastic background they form). 
We show five of the tasks in full in appendix \ref{app:examples} and keep the other 15 private, as is common for benchmarks in the field -- see e.g. TPBench \cite{Chung:2025nsd} and CritPt \cite{Zhu:2025qnm} -- given any published task and its answer will quickly enter the training data of future models and hence render the benchmark uninformative very quickly.

\section{Benchmark Results}
\label{sec:max-effort-results}
\label{sec:leaderboard-cost-time}

\begin{figure}[htp!]
\centering
\includegraphics[width=\linewidth]{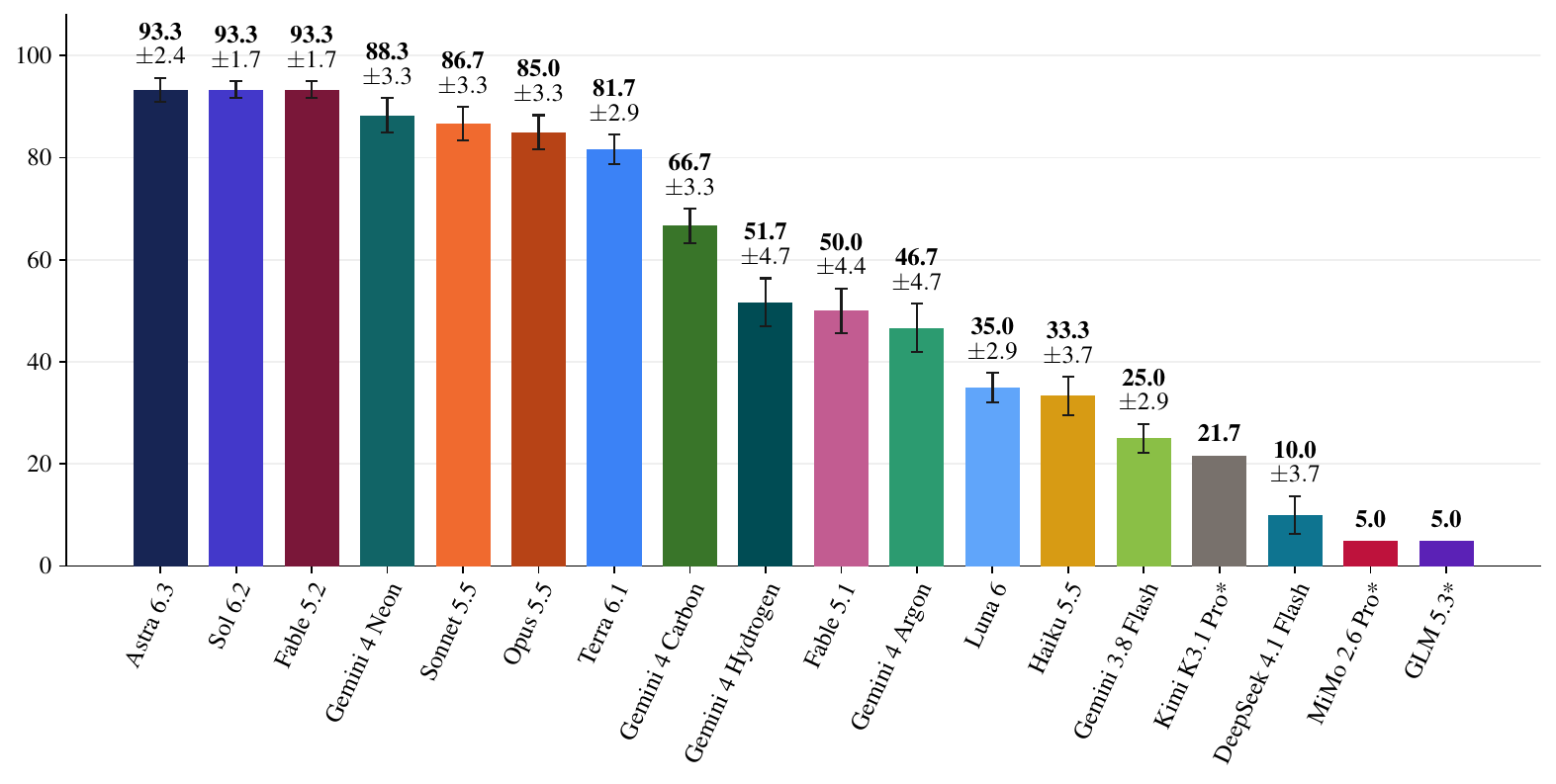}
\caption{
Here we show the maximum-effort score for each model, as in fig.~\ref{fig:benchmark-comparison}, but here show only the \xActBench{} score together with its error (calculated as described in section~\ref{sec:methodology}). Models marked with an asterisk only have a single run per task and hence no associated estimated errors.
The score is the percentage of all 60 runs (20 tasks, each run three times) that models answer correctly. As in previous figures, of the Astra and Sol model families, only Astra 6.3 and Sol 6.2 are shown. 
}
\label{fig:max-effort-ranking}
\end{figure}

\begin{figure}[t!]
\centering
\includegraphics[width=\linewidth]{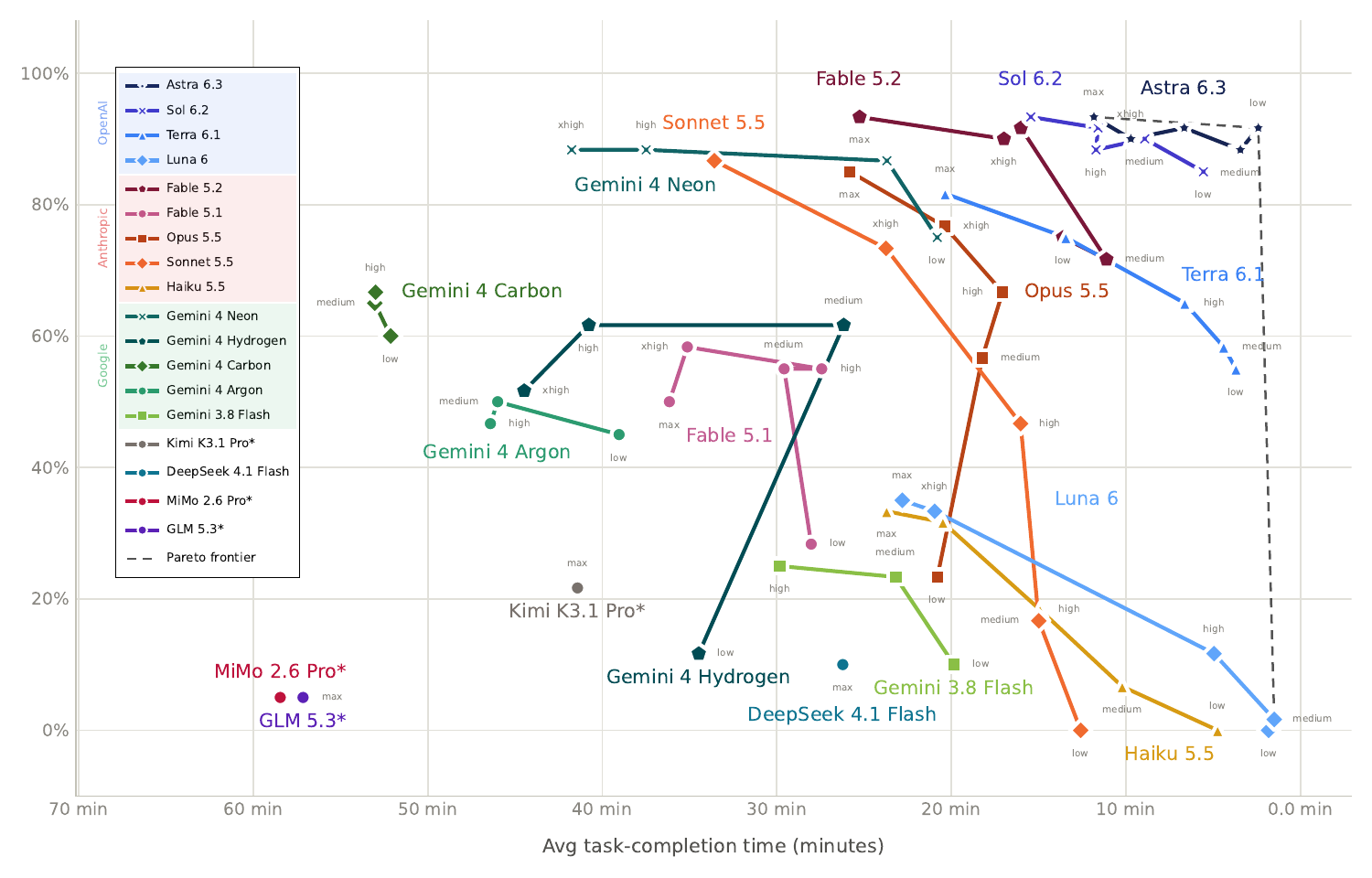}
\caption{Here we compare the \xActBench{} score vs average time taken to complete a task, so the same as fig. \ref{fig:leaderboard-cost}, but with average cost replaced by average time taken. As before, the dashed line marks the `Pareto frontier', i.e. the line connecting best-performing LLMs for a given time `budget'. Roughly speaking, we see that OpenAI models are the most time-efficient, followed by Anthropic models, followed by Gemini/Google models as well as open-weight models such as Kimi K3.1 Pro and DeepSeek V4.1 Flash. MiMo-V2.6-Pro and GLM 5.3 do not make significant progress and time out on most tasks, so their time-taken is effectively set by the 1-hour time limit of the benchmark. It is also noticeable that, as discussed in more detail in section~\ref{sec:max-effort-results}, increased effort does not always imply increased time taken, but sometimes a more efficient approach taken by higher effort models can lead to an overall reduction in time (relative to a lower effort run).}
\label{fig:leaderboard-time}
\end{figure}

Having discussed the benchmark methodology and task design, we now report our main results. The key takeaways are illustrated in figs. \ref{fig:leaderboard-cost},  \ref{fig:max-effort-ranking}, and \ref{fig:leaderboard-time}. As is clearly visible in all of these figures, model scores span a very wide range, from only a few percent to above ninety percent (figs.~\ref{fig:leaderboard-cost} and~\ref{fig:max-effort-ranking}), so the benchmark indeed discriminates between current/recent models.

Fig. \ref{fig:leaderboard-cost} shows the model's benchmark score vs the average cost of running a task using that model. We show scores and running costs for a variety of LLMs and effort levels. 
Note the Pareto frontier we have highlighted in the plot, which identifies which configurations obtain the best scores for a given cost. Unsurprisingly, the preferred model therefore depends on the desired accuracy and available budget. 
Above a score of about 35\% the Pareto frontier consists only of OpenAI models. For several Google models it is noticeable that effort has a relatively small effect: For Gemini 4 Argon and Carbon effort makes little difference to either score or cost -- they vary by only 5 and 7 percentage points across their effort levels -- whereas for Neon both rise with effort, although its score levels off quickly. It is also noticeable that especially Fable 5.1 and Gemini Hydrogen run into timing issues at their highest effort levels, e.g. leading to extra failures due to esceeding the one hour timing limit.
While API-pricing is unlikely to reflect the actual cost of using LLMs for these tasks for the vast majority of researchers, given the widespread use of heavily subsidised subscriptions, for a given model family the relative price of running a task is still an excellent proxy for the relative amount of subscription-included usage a task consumes compared to another model or effort level accessible within the same subscription.
In fig. \ref{fig:max-effort-ranking} we then highlight the maximum-effort score a given LLM receives in our benchmark. As expected, this is almost always also its best score, the exceptions being Fable 5.1 (best at xhigh), Gemini 4 Argon (medium) and Gemini 4 Hydrogen (medium and high), as well as the Astra 6, Astra 6.2 and Sol 6.1 models we will discuss later (all best at xhigh), and we also quantify the error in that score -- see section~\ref{sec:methodology} for a discussion of how that error is quantified here and potential alternative ways this could be measured.

Finally, fig. \ref{fig:leaderboard-time} is a counterpart to fig. \ref{fig:leaderboard-cost}, but instead of the average cost per task we here focus on the average time taken to complete a task. One feature that is immediately apparent here is that increased effort level and (and an increased amount of) time taken correlate, but not perfectly so. For some models, e.g. Opus 5.5, increased effort levels in some cases both improve the benchmark performance and speed up the computation of the result. This is perhaps not altogether that surprising, especially given this tends to take place at lower effort levels. If a sufficiently low effort level reduces the model's relevant intelligence to the point that it repeatedly approaches the task in a wrong way or introduces mistakes it then has to diagnose and fix again later, then it can be faster for the model to e.g. weigh the approach and its options in a little more detail at a higher effort level and waste less time on unsuccessful quick-fire attempts. Overall we notice that OpenAI models are extremely quick in comparison to those of other providers, Anthropic models slot in next and Gemini/Google models as well as open-weight alternatives are comparatively slow. It is worth recalling that 60 minutes is the time limit given for each LLM to produce an answer -- we will explore the effect of this constraint in more detail in section~\ref{sec:lessons} -- and it is worth pointing out that especially MiMo-V2.6-Pro and GLM 5.3 (as well as, to a lesser extent, pre-Neon Gemini models at high efforts) struggle to complete their computations in that timeframe and are the only models regularly failing a task due to timing out.

\paragraph{Failure modes}
Following our discussion of the overall benchmark performance of the tested LLMs, an obvious question is to ask how models fail when they do not successfully reproduce the correct answer to a task. Are there common failure patterns and, if there are, what are they? Generally speaking, we encounter different types of failures rather reminiscent of the ways in which human researchers may struggle with such tasks as well. 
Common examples across model families include erroneously discarding some branches of solutions, declaring two identical solutions as physically different, issues with incorrectly or inconsistently setting boundary conditions, incorrectly truncating an expansion in a small parameter, failing to correctly use a set of constraints to solve for a set of variables, not realising that mass and kinetic matrix mixing terms can affect the propagating degrees of freedom etc. Weaker models can also struggle with code syntax in the sense that they will also produce Mathematica/Wolfram code that runs -- the days of LLMs producing code that will not compile are gone, see \cite{Wolfram:llmbenchmark} -- but e.g. drop parts of an answer because line breaks in the answer are parsed incorrectly and lead to accidental truncations (e.g. observed for Haiku max). 
The weakest and lower effort models also sometimes do not make any significant progress on a task at all (sometimes giving up and sometimes going in circles until the time limit), e.g. observed for Haiku and MiMo-V2.6-Pro. 

\paragraph{The effect of effort}
The effect of increasing effort is not as clear-cut as one might have expected and differs between models.
Most Anthropic and OpenAI models tend to have a fairly monotonic increase in accuracy (i.e. benchmark score) with increasing effort, although the range covered differs. For example, Opus 5.5 improves from about $23\%$ at low effort to $85\%$ at maximum effort, Sonnet 5.5 from zero to about $87\%$, Terra 6.1 improves more gradually from $55\%$ to about $82\%$, while Luna 6 improves from zero to about $35\%$. Leading OpenAI models (the Astra and Sol families) used to have a tendency to `overthink' at the highest efforts\footnote{As an example, we have observed instances of over-generalising answers, presenting identical solutions as different after initially having recast them in different forms and then failing to establish equivalence. This can lead to incorrect answers, e.g. wrongly stating the number of different valid solutions present.} and, noticeably, to perform slightly worse at maximum vs xhigh effort levels -- at least up to Astra 6.2 and Sol 6.1. For Sol 6.2 and Astra 6.3 maximum effort scores highest, and Astra 6.3 in particular scores between 88\% and 93\% at every effort level, so that for this model effort mainly changes the cost. The performance of Google/Gemini models on this benchmark, on the other hand, used to be almost independent of effort -- both Carbon and Argon have almost identical scores for all effort levels -- but the Hydrogen and Neon models have broken this trend recently.
At least for the most recent models, effort therefore fairly universally scales with accuracy (with some exceptions already close to saturating their scores at low effort, as Astra 6.3 does), while previous model iterations were more likely to suffer from capability limitations that additional effort alone could not resolve. 
Cost, on the other hand, generally grows with effort also where the score barely changes: Fable 5.2 gains a single percentage point from high to maximum effort ($92\%$ to $93\%$) while its average cost per task nearly triples (from \$2.84 to \$8.35), and Neon scores $88\%$ at both high and xhigh effort while its cost rises from \$4.09 to \$5.62. For models whose score saturates early, e.g. the Astra and Sol families, a lower effort level is often the most cost-effective choice -- Astra 6.3 reaches $92\%$ at low effort for \$0.34 per task, against $93\%$ for \$2.28 at maximum effort.

\paragraph{Creativity}
An interesting question is whether the way LLMs solve the tasks presented is creative in a meaningful sense. What counts as creative is of course very much up for debate and we shall have no novel philosophical insights to offer here, but it behoves us to make a few empirical observations. The reference solution provided for a task naturally solves the problem in one particular way, the way the authors of that task felt was most natural. But often this method/approach is not unique. And, indeed, we find several examples where LLMs solved tasks in a number of different ways, different from each other and from the reference solution. 
Examples include using different techniques and identities to simplify intermediate expressions in a calculation, to 
construct interaction vertices, 
to extract leading order terms in an action while using alternative decompositions, or to obtain one-loop counterterms via a variety of methods.
While none of these are examples of outstanding creativity -- it is fair to assume that the tasks are likely not challenging or open at a level that would allow displaying this -- this nevertheless illustrates  the capability of models to choose different physical representations or computational methods, beyond e.g. simply changing notation.

\section{Lessons Learned}\label{sec:lessons}

\begin{figure}[t!]
\centering
\includegraphics[width=\textwidth]{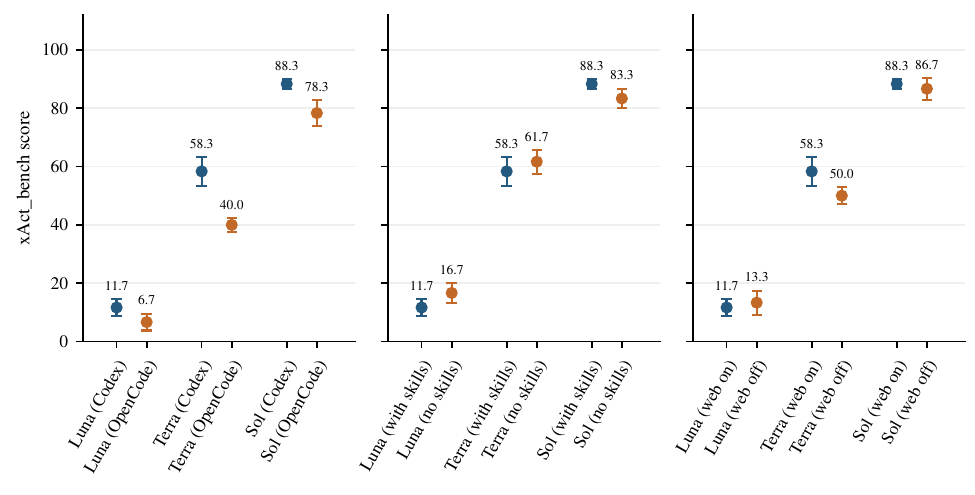}
\caption{Here we summarise the results from a number of comparison runs, probing: The effect of the harness ({\bf left}), the effect of adding the two skills provided with this benchmark ({\bf middle}), and the effect of enabling full web access (our default) vs. disabling this ({\bf right}). 
\xActBench{} scores are shown for the original baseline as well as for comparison runs with different setups. The models used here are GPT-6 Luna with high effort, GPT-6.1 Terra with medium effort, and GPT-6.1  Sol with medium effort, so this test is far from comprehensive, but nevertheless offers some initial insights.}
\label{fig:comparison-scores-combined}
\end{figure}

Beyond assessing overall model capabilities and interpreting what this implies for the optimal settings and bottlenecks of models, running \xActBench{} has also allowed us to address a number of interesting complementary questions, perhaps of more immediate use to researchers who want to employ these tools in their own work than the scores themselves. We here discuss five of them: the choice of harness, the effect of enabling/disabling web access, the usefulness of skills, the effect of time limits, and how interpretable the derivations produced by different models are. For the first three we re-ran the full benchmark (all 20 tasks, with three counted attempts per task) for a range of models representative of different capability levels in the benchmark. Namely, Luna 6 at high effort and Terra 6.1 and Sol 6.1 at medium effort, which have benchmark scores of $11.7\%$, $58.3\%$ and $88.3\%$, respectively. We change one aspect of the production setup at a time, and fig.~\ref{fig:comparison-scores-combined} shows the resulting scores. 

\paragraph{Harness comparison}
A natural question for anyone intending to use a given LLM for their work is to what extent the model itself drives the accuracy of answers, or whether e.g. the harness it runs in matters too (we will get to other factors modifying the model's context below). 
To gain some insight into this we here investigate a small comparison set: We run the three OpenAI models named above in OpenCode in addition to their native Codex harness, both on the whole benchmark as per the above specifications. All three score significantly lower in OpenCode (Luna drops from 11.7\% to 6.7\%, Terra from 58.3\% to 40.0\% and Sol from 88.3\% to 78.3\%) and pooled over the three models 95 against 75 of 180 attempts pass.
Such a sizeable difference appears surprising at first sight. But looking at the runs in more detail we find that the difference is indeed not driven by any effect on the physical understanding of the configuration. Indeed, among attempts that delivered a \texttt{submission.m} the pass rates in the two harnesses are essentially identical (61\% and 60\% for Terra, 90\% in both for Sol) and the gap comes mainly from attempts that ended without any submission (31 in OpenCode against 5 in Codex). These have two distinct causes. In 18 runs Terra gave up within the first few minutes and after a handful of Mathematica/Wolfram calls, typically stating that it could not complete the derivation and so had not written a submission, which it rarely does in Codex. 
The system prompt given by the harness therefore appears to encourage models to be more persistent in Codex, and indeed the Codex system prompt explicitly tells the model to persist until the goal is complete and not to settle for a partial solution, whereas the OpenCode prompt for these models is much shorter in general and contains no such instruction.
That induced persistence pays off in the benchmark score, so we still find evidence for one of the perhaps somewhat unintuitive features of AI-assisted workflows: that telling LLMs to try harder produces better answers. 
A second cause affects Sol and Terra runs (8 Sol runs, and 2 Terra runs), where the final exporting of the computed answer into the submission file was made conditional on a command-line flag that was never passed on -- this effect alone accounts for every task in which Sol does better in Codex compared to OpenCode.  
Overall this means that the harness, and hence the system prompt, can matter significantly for model performance in \xActBench{}, even when it does not directly affect physics capabilities. 

\paragraph{The relevance of web-access}
How much web access changes the likelihood of success is another natural question to ask. One might well expect that being able to look up related papers, standard formulae or software documentation lets a model refine its context for a problem beyond what is stored in its trained weights.\footnote{So importantly this is relevant not only for the obvious case of a recent paper containing the answer being available online.} 
It is instructive to note that the models do indeed make frequent use of web access in \xActBench{}: About two thirds of the runs used it, typically with three calls per run. Perhaps surprisingly, we find no significant evidence that this helps -- see the right panel of fig.~\ref{fig:comparison-scores-combined}. Without web access Luna's score rises from 11.7\% to 13.3\%, while Terra's falls from 58.3\% to 50.0\% and Sol's from 88.3\% to 86.7\%, so only Terra provides some mild indication that web access helped improve accuracy.
Interestingly, the models searched exclusively for physics literature (closely related work, papers and standard references on the arXiv) and not one of the more than 400 queries we inspected concerned xAct or Mathematica documentation. Runs that searched also passed less often than runs that did not (e.g. for Terra in 13 of 33 cases, against 16 of 21), but this is likely because models search on the tasks they find challenging, not because searching for supporting literature in itself hurts.

\paragraph{Skills or no skills}
All main runs give the models two generic skills, one for carrying out xAct tensor computations and one for running heavy Mathematica computations safely (bounding their run time and memory, structuring scripts and surfacing kernel messages). 
This setup was motivated by our own previous experience of working with leading models at the time we started creating this benchmark, such as Opus 4.8. At that time including such skills proved to be essential: Without them, models frequently ran Mathematica scripts that got stuck on a hanging kernel or in an endless calculation, and instructions such as the ones provided in the skills used here would help the model overcome such issues. 
However, it turns out that for current models this is no longer a frequent issue and a generic baseline skill for operating a particular piece of software now seems much less useful than it once was.\footnote{Note that this does not mean that skills are no longer useful at all. For example, a skill that collects the lessons learned during an ongoing computation can remain a very useful way of recording and building up expertise, especially when several LLM agents work on the same problem and can share knowledge in this way.}
This is, unsurprisingly, in line with guidance from model providers, which recommends keeping the instructions loaded into every session short and limited to what the model could not work out by itself, since every additional line takes up some of the model's attention on every task \cite{Anthropic:2026bestpractices}. For current models, our finding therefore also suggests that using somewhat generic baseline (software use) skills therefore potentially adds more distracting context than useful guidance.
Removing the two skills changes surprisingly little -- see the middle panel of fig.~\ref{fig:comparison-scores-combined}: Luna's score rises from 11.7\% to 16.7\% and Terra's from 58.3\% to 61.7\%, while Sol's drops from 88.3\% to 83.3\%. It is, however, noticeable that the only positive difference is obtained for the strongest model in the comparison set. We have observed that weaker and lower effort models more frequently do not fully ingest the provided skills at all, so it seems plausible that a threshold amount of intelligence is required to make good use of the skills, although none of the three differences is statistically significant. This contrasts with complementary findings by SkillsBench \cite{Li:2026skillsbench}, where curated, task-specific skills let smaller models match larger ones without skills, but agrees with its finding that focused skills work better than exhaustive ones. 

\paragraph{Time limits}
All scores in the previous section are for a time limit of one hour per attempt. Models are told about this limit with the instructions appended to every prompt stating that the answer must be submitted within one hour and that a run without a submission by then counts as a fail.
To see how much this limit matters, we also computed scores without it: We drop every attempt that reached the limit without a passing answer and, where we have them (only for the Gemini models), replace it by additional runs with a three-hour limit. Appendix~\ref{app:no-timeouts} shows the resulting cost and time leaderboards in fig.~\ref{fig:leaderboard-no-timeouts}. For most models the time limit has next to no effect: The scores of all OpenAI and Anthropic configurations change by at most about 2 percentage points, and most of them not at all. 
The lower score of Fable 5.1 at max compared to xhigh effort therefore also remains -- at max effort Fable 5.1 several times spends (almost) an entire attempt in extended thinking without delivering an answer, but several of these attempts end before the hour is up, when Claude Code stops after repeatedly hitting output-token limit. The remaining difference comes from wrong answers on a handful of tasks with only one to three remaining attempts each.
The Google models are the clear exception, and Gemini 4 Hydrogen in particular. There the score e.g. changes from 61.7\% to 89.2\% at high effort and from 51.7\% to 90.0\% at xhigh effort. Note that this also removes the odd ordering of its timed scores, for which xhigh effort scored below both medium and high effort -- given more time, xhigh is in fact its best setting. Gemini 4 Argon gains 12 to 17 points at every effort level, Gemini 4 Carbon 12 to 24 points and Gemini 4 Neon 10 points at low effort, while Neon at medium effort and above changes by at most 7 points and Gemini 3.8 Flash by at most about 3. Since Neon already scores 87--88\% within the hour from medium effort upwards, the Hydrogen result is perhaps best viewed as an anomaly of a previous model. One point that is worth stressing, however, is that Gemini 4 Neon improves sufficiently to join the very frontier set of models and indeed achieves the top score of $95\%$ at high effort, without the timeout limit. So this is both evidence that its performance keeps improving when given more time and that, with a sufficiently extended time limit, it performs as well as the top-performing Astra 6.3, Sol 6.2 and Fable 5.2 models (the difference between $93.3\%$ and $95\%$ is due to a single run, so almost certainly within the noise and should not be over-interpreted). 
Going back to assessing the overall impact of the time limit, for current frontier models apart from Google/Gemini ones, one hour seems like a more than reasonable time window to expect completion on the tasks in this benchmark, while Google/Gemini models still gain from an extended time window. 

\paragraph{Interpretability} An aspect of AI-assisted workflows that is crucial for everyday use in research settings, but challenging to benchmark, is how interpretable e.g. LLM-generated derivations are. While a generated .m or .nb Mathematica file is of course easily inspectable and editable in principle, there is still a significant practical difference between LLMs which logically organise and explain/comment their derivation and ones where the rationale guiding steps in the derivation is highly unclear. Again this can be somewhat improved by supplying appropriate skills, but in running and evaluating this benchmark we nevertheless noticed significant differences between models in this respect. Take Sol 6.1 and Opus 5.5 as an example comparison: While Sol consistently produced more correct solutions to tasks, it has a relative tendency to be obscure and it was necessary for us to spend significantly more time auditing and inspecting the results of its runs than was required for Opus. For Opus this was significantly quicker, because derivations were generally easier to follow and clearer, even if wrong. So, while this is not an aspect that is easily benchmarkable, this is a factor that needs to be kept in mind when working with such models day-to-day. For a human-in-the-loop derivation of novel results, it can be more advantageous to work with a slightly weaker (in terms of generating correct solutions) model, as long as that model provides more interpretable and understandable outputs. 

\section{The latest model generation}\label{sec:novdec2026}

With the ongoing breathless pace of LLM development, naturally the finalising stages of this benchmark and paper saw the appearance of highly relevant and strong models: In particular,  Astra 6.2 and 6.3, Sol 6.2, Fable 5.2 and Neon. They have already been included in the discussion of previous sections, but it nevertheless seems apt to explicitly discuss some particularly interesting aspects of the most recent developments, and also to highlight how these models have improved on their predecessors. We do so here, grouping discussions of model families by their provider.

\paragraph{OpenAI models}

\begin{figure}[t]
\centering
\includegraphics[width=\linewidth]{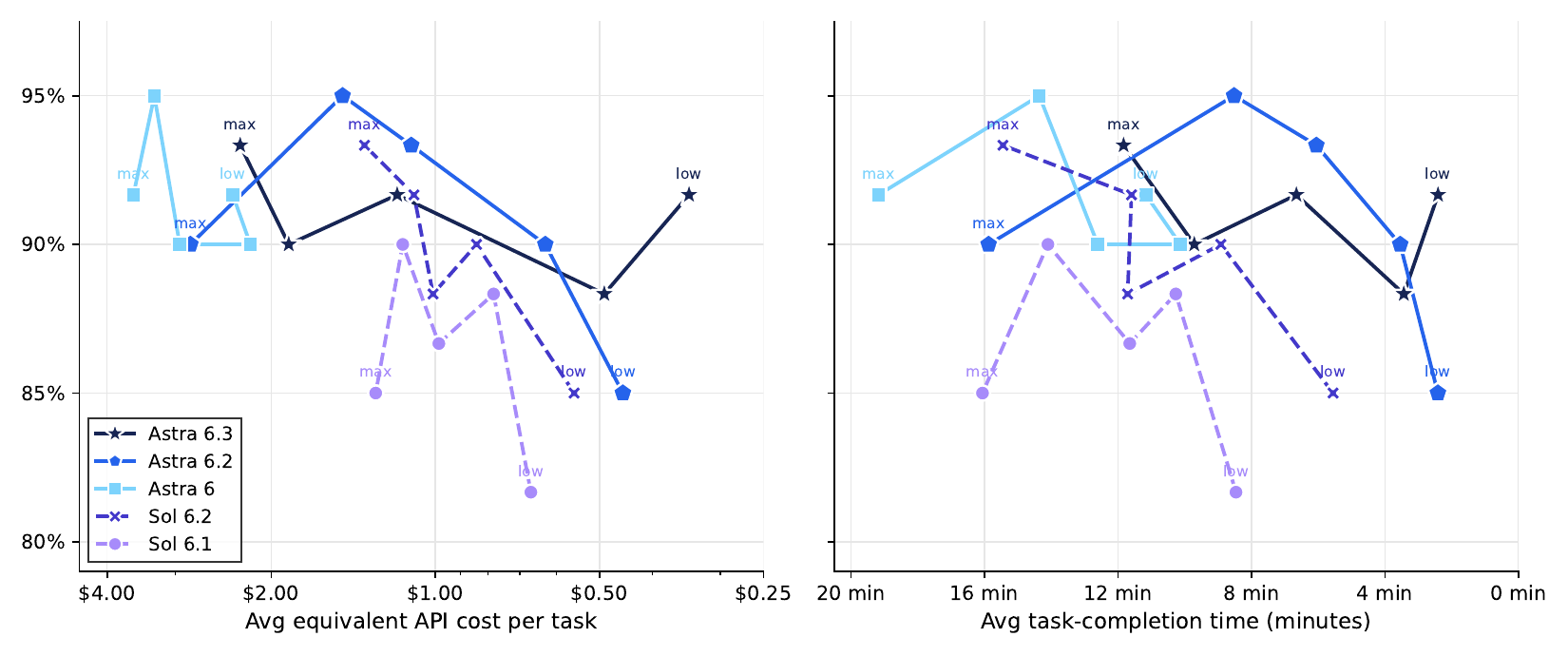}
\caption{
In previous figures we only showed Astra 6.3 and Sol 6.2 from the Astra and Sol model families, so here we show both \xActBench{} score vs. cost and vs. time results for the members of those families (solid/dashed lines for Astra/Sol models). This suggests  that, within the context of this benchmark, Sol 6.2 is a slight improvement in performance over Sol 6.1, with very similar cost and time profiles. Meanwhile, the performance of Astra models is rather similar in terms of benchmark score, although interestingly both 6 and 6.2 had slightly higher peak performances (likely due to statistical fluctuations). However, both cost and time taken improve significantly going from Astra 6 to newer generations, with little movement between 6.2 and 6.3 Astra versions. Note that we have zoomed in on the region these configurations occupy and that effort increases from low to max along each line, and only the two ends are labelled. 
}
\label{fig:openai-frontier}
\end{figure}

Astra and Sol models have been consistently scoring close to $90\%$ on \xActBench{}, see fig.~\ref{fig:openai-frontier}. Astra 6.2 and Sol 6.2, in particular, perform very similarly to their v6 and v6.1 ancestors, but the dramatic time and cost reduction for Astra 6.2 at lower (still very high-performing) effort levels is remarkable and arguably makes this model/effort combination a very strong baseline candidate. 
Astra 6.2 at xhigh effort also scores slightly above Astra 6.3 at max effort ($95\%$ vs.\ $93\%$). Interestingly, the same ordering appears in the Mathematical Sciences subset of Terminal-Bench-Science \cite{Terminal-Bench-Science_2026} ($96\%$ vs.\ $88\%$), while in its Physical Sciences subset Astra 6.3 scores higher ($80\%$ vs.\ $71\%$) -- given that our tasks sit more towards the mathematical end of the physical sciences, it is possible both dips are driven by the same underlying effects, although as before we caution against over-interpreting features that are subtle enough that they may just be due to statistical fluctuations). 
However, interpretability as discussed in the previous section remains a concern with the v6, v6.1 and v6.2 families of models. While the accuracy of answers and hence score in the benchmark is excellent for these models, the way their reasoning is presented is somewhat convoluted and, at times, incoherent, at least in our experience. 
Astra 6.3, which only appeared very recently and hence we have used for the least amount of time, does seem to significantly improve on this, however, and produce high accuracy {\it and} much more interpretable answers, so indeed does appear to be a significant step forward for everyday research work.

\paragraph{Anthropic models}

While OpenAI models had reached top-tier scores in \xActBench{} in the last few model generations, Fable 5.2 is a significant leap forward in the context of this benchmark for Anthropic models -- as strong as e.g. Astra 6.2, so providing excellent model accuracy, but also retaining the relatively strong interpretability features of e.g. Opus 5.5. It is relatively straightforward to interact with as a model and to understand the presented reasoning, much more so than pre-Astra 6.3 OpenAI models. Also note the significant improvements in accuracy, cost and time taken (i.e. remarkably an improvement in all three!) over Fable 5.1.

\paragraph{Google models}

The Carbon and Argon models were less accurate, slower and more expensive than top-tier competitor models,  but it is interesting to observe that especially Neon (and, to a lesser extent and contingent on much larger time budgets, Hydrogen) provides another model with top-tier performance in this benchmark with a $\sim 90\%$ score and also comparable cost to other frontier models. The time taken per task by Google/Gemini models is still significantly longer than for other frontier models, but for tasks that are not time-sensitive, Neon performs similarly well to its competitors. 

\section{Conclusions}\label{sec:conclusions}

Large language models are clearly on a highly impressive trajectory in terms of their capability to solve scientific problems. 
With the right guidance, LLMs now produce genuine novel research results. A particularly striking illustration from mathematics is the recent, claimed Alp\"{o}ge-Claude proof of the Riemann hypothesis \cite{Alpoge:2026remark}, while in physics a Lean-verified construction of pure Yang--Mills theory by an OpenAI model \cite{YangMills:2026openai}, followed weeks later by a second, Claude-assisted construction \cite{Wood:2026quanta}, partially solves the corresponding Millennium Prize problem.
So prolonged human-in-the-loop derivations are clearly already at the very cutting edge of research in at least some branches of both physics and mathematics. 
Our \xActBench{} results presented here now highlight to what extent that capability already extends to research-level calculations in theoretical cosmology and gravitational wave physics.  
One clear outcome is that 2026 has seen the transition from models that were barely able to perform research level tasks in these domains to the most recent set of frontier models that is capable of solving the vast majority of tasks in this benchmark. While the overall scores of models tested span from below 10\% to above 90\%, Astra 6.3, Sol 6.2 and Fable 5.2 share the top $93.3\%$ score, with Astra 6.3 noticeably already coming relatively close to this at low effort and for very little cost. 
In addition to the main benchmark scores, we also found that the choice of harness matters, while enabling or disabling web access makes no significant difference in our comparison runs. 
Finally, interpretability also differs between models, with visible improvements in the latest frontier models such as Astra 6.3 and Fable 5.2. Given the rapid pace of progress throughout 2026, it will be fascinating to see what 2027 brings in terms of scientific capabilities in the domains we have explored here. 

\section*{Acknowledgments}
JN acknowledges support from an STFC Ernest Rutherford Fellowship (ST/S004572/1). DD, LS and NS are supported by STFC. SS is supported by a JSPS Postdoctoral Fellowship for Research in Japan P26702 and by JSPS KAKENHI Grant No.\ JP26KF0229, and acknowledges support from the ERC Starting Grant SHADE (Grant No.\ StG 949572). We also acknowledge Anthropic for providing access to their models through the Claude for Scientists Team Plan, and Google through the Gemini for Science program.
\appendix

\section{Example tasks}\label{app:examples}

Here we show five of the 20 tasks comprising this benchmark, each with a short description of its context, followed by the prompt as given to the models (without the shared instructions of section \ref{sec:methodology}, which are added to every prompt).

\paragraph{Example task 1 (trispectrum)}
The quartic action of the curvature perturbation in three-form inflation \cite{Mulryne:2012ax}. Through the dual description of the three-form the target can be related to the general single-field result of \cite{Arroja:2008ga}, so the prompt asks for the three-form to be perturbed directly.
\begin{quote}\small
Consider Einstein gravity minimally coupled to a massive three-form
$A_{\mu\nu\rho}$ (units $8\pi G=1$, signature $(-,+,+,+)$),
\[
S=\int d^4x\,\sqrt{-g}\,\Big[\frac12 R-\frac1{48}F_{\mu\nu\rho\sigma}F^{\mu\nu\rho\sigma}-V(A_{\mu\nu\rho}A^{\mu\nu\rho})\Big],
\qquad F_{\mu\nu\rho\sigma}=4\,\partial_{[\mu}A_{\nu\rho\sigma]},
\]
with $V$ arbitrary, on a spatially flat FLRW background
$ds^2=-dt^2+a^2(t)\,d\mathbf x^2$, with a homogeneous and isotropic three-form
solving the background equations of motion.

Let $\zeta$ be the comoving curvature perturbation, with spatial metric
$a^2e^{2\zeta}\delta_{ij}$, and consider perturbations that depend only on $t$
and one spatial coordinate. Perturb the three-form directly; a derivation in
\texttt{calculation.m} that recasts the theory in terms of other field content is not
accepted.

Write the off-shell quartic action for $\zeta$ without second or higher time
derivatives of $\zeta$, using integrations by parts and discarding total derivatives. Find the coefficient $c$ of
its $\dot\zeta^{\,4}$ term,
\[
S_4\supset\int dt\,d^3x\;c\,\dot\zeta^{\,4}.
\]
\end{quote}

\paragraph{Example task 2 (multi-field inflation)}
The turn rate of the inflationary trajectory for three non-minimally coupled scalars, extending the two-field model of \cite{Ferreira:2018qss}, for which the turn rate vanishes.
\begin{quote}\small
Consider three real scalar fields $\phi_1,\phi_2,\phi_3$, each with a canonical kinetic term,
coupled non-minimally to gravity through the Jordan-frame action (mostly-plus signature, with curvature conventions such that the
Einstein--Hilbert action is $+\tfrac{M_P^2}{2}\int d^4x\,\sqrt{-g}\,R$)
\[S=\int d^4x\,\sqrt{-g}\,\Big[-\tfrac{1}{12}\big(\alpha_1\phi_1^2+\alpha_2\phi_2^2+\alpha_3\phi_3^2\big)R-\tfrac12\sum_{i=1}^{3}\partial_\mu\phi_i\,\partial^\mu\phi_i-V\Big],\]
\[V=\lambda_{11}\phi_1^4+\lambda_{22}\phi_2^4+\lambda_{33}\phi_3^4+\lambda_{12}\phi_1^2\phi_2^2+\lambda_{23}\phi_2^2\phi_3^2+\lambda_{13}\phi_1^2\phi_3^2,\]
with no other mass scale. Assume the couplings are such that the effective Planck mass is
positive and the potential supports slow-roll inflation.

Work in the Einstein frame. At leading order in the slow-roll approximation, find the squared
dimensionless turn rate $(\Omega/H)^2$ of the inflationary trajectory in field space. $\Omega$ is
the rate at which the unit tangent to the trajectory rotates, measured with the field-space
metric, and $H$ is the Hubble rate. Give it as a function of the fields and couplings at a point
on the trajectory.

Compute this with xAct by writing and running Mathematica \texttt{.m} files.
\end{quote}

\paragraph{Example task 3 (dark energy-induced running Planck mass)}
The running of the effective Planck mass \cite{Bellini:2014fua} on a tracker solution of a shift-symmetric Horndeski theory \cite{Kobayashi:2011nu}, here written in a form that differs from the standard Horndeski one by total derivatives.
\begin{quote}\small
Consider the scalar--tensor theory, in signature \((-,+,+,+)\),
\[
S=\int d^4x\,\sqrt{-g}\,\mathcal L+S_{\rm m},
\]
with \(X=-\tfrac12\nabla_\mu\phi\nabla^\mu\phi\) and, for \(n=2,3\),
\[
\begin{aligned}
\mathcal R_n={}&
\frac{\phi}{2}X^{n-1}R\Box\phi
+\frac{(n-1)\phi}{2}X^{n-2}R\nabla_\mu X\nabla^\mu\phi\\
&-\frac{\phi^2}{4}X^{n-1}\Box R
-\frac{(n-1)\phi^2}{4}X^{n-2}\nabla_\mu X\nabla^\mu R,
\end{aligned}
\]
\[
\begin{aligned}
\mathcal L={}&-X+c_{02}\frac{X^2}{\Lambda_2^4}
+\frac{M_{\rm Pl}^2}{2}R
+\frac{e_{01}}{\Lambda_3^6}\mathcal R_2
+\frac{e_{02}}{\Lambda_3^6\Lambda_2^4}\mathcal R_3\\
&+\phi\,\Box\!\left[
\left(2e_{01}\frac{X}{\Lambda_3^6}
+3e_{02}\frac{X^2}{\Lambda_3^6\Lambda_2^4}\right)\Box\phi\right]\\
&-\phi\,\nabla_\nu\nabla_\mu\!\left[
\left(2e_{01}\frac{X}{\Lambda_3^6}
+3e_{02}\frac{X^2}{\Lambda_3^6\Lambda_2^4}\right)
\nabla^\mu\nabla^\nu\phi\right].
\end{aligned}
\]
Here \(\Lambda_2^4=M_{\rm Pl}^2H_0^2\) and \(\Lambda_3^3=M_{\rm Pl}H_0^2\),
where \(H_0\) is the present Hubble rate; \(c_{02}\), \(e_{01}\) and \(e_{02}\)
are dimensionless constants, and \(S_{\rm m}\) describes pressureless matter
minimally coupled to \(g_{\mu\nu}\).

On a spatially flat FRW background with Hubble rate \(H(t)\), consider the
solution branch on which \(\xi\equiv H\dot\phi/(M_{\rm Pl}H_0^2)\) is a non-zero
constant. Today, matter makes up 30\% and the scalar 70\% of the total energy
density; there is no radiation.

On this branch, compute the running of the effective Planck mass,
\(\alpha_M=d\ln M_*^2/d\ln a\), after eliminating \(c_{02}\), \(e_{01}\) and
\(e_{02}\). Express it in terms of \(\xi\), \(H\), \(\dot H\) and \(H_0\).
\end{quote}

\paragraph{Example task 4 (Vainshtein and Chameleon screening)}
The Vainshtein radius of an overdensity for a scalar that screens through both the Vainshtein and the Chameleon mechanism \cite{Sirera:2026kzx}. This paper appeared while we were running the benchmark, so this task is run offline for models that have appeared after the publication of this paper (see section \ref{sec:methodology}).
\begin{quote}\small

Consider a scalar field that realises both Vainshtein and Chameleon screening
simultaneously, governed by the scalar-tensor action
\[
S = \int \mathrm{d}^4x\,\sqrt{-g}\left[
\frac{M_{\rm Pl}^2}{2}\,e^{-2\alpha\phi/M_{\rm Pl}}\,R
- \frac{1}{2}(\partial\phi)^2
- \frac{\Lambda_2^5 c_2}{\phi}
- \frac{c_3}{2\Lambda_3^3}(\partial\phi)^2\,\Box\phi
\right] + S_m ,
\qquad \Box\phi = g^{\mu\nu}\nabla_\mu\nabla_\nu\phi ,
\]
with a non-relativistic matter source of density $\rho_m$ and order-one constants
$c_2$, $c_3$, $\alpha$. Work to leading order in $\phi/M_{\rm Pl}$, with $\alpha$
held fixed.

Take a static, spherically symmetric top-hat overdensity of physical radius $R_s$
(density $\rho_{\rm in}$ for $r<R_s$, dilute background of
density $\rho_{\rm bg}<\rho_{\rm in}$ outside) in the weak-field, quasi-static,
sub-horizon regime. The body is deeply Chameleon-screened: throughout the core
the field is pinned at its density-dependent minimum for $\rho_{\rm in}$,
departing from it only across a thin surface layer, and rolls to its minimum for
$\rho_{\rm bg}$ in the exterior.

The Vainshtein screening radius $r_{\rm V+Ch}$ is the radius at which the
Galileon and kinetic terms of the discriminant of the once-integrated (radial)
field equation are equal in magnitude.

Consider the strong-coupling regime in which the Vainshtein sphere extends far
beyond the source, $r_{\rm V+Ch}\gg R_s$, so that the whole nonlinear exterior
contributes to the field's climb from its interior minimum to its background
minimum. Retaining the exact nonlinear exterior gradient, compute the mixed
Vainshtein radius $r_{\rm V+Ch}$ in this regime, in terms of the parameters of
the action and of the density profile. Give the closed-form result.
\end{quote}

\paragraph{Example task 5 (massive gravity interactions)}
The interactions quadratic in the metric perturbation and cubic in the helicity-0 mode of dRGT massive gravity \cite{deRham:2010ik,deRham:2010kj}, for general $\alpha_3$ and $\alpha_4$.
\begin{quote}\small
Consider the four-dimensional theory with signature $(-,+,+,+)$ and action
\[S=\frac{M_P^2}{2}\int d^4x\,\sqrt{-g}\,\Big[R+2m^2\big(e_2(\mathcal K)+\alpha_3\,e_3(\mathcal K)+\alpha_4\,e_4(\mathcal K)\big)\Big],\]
where $\mathcal K^\mu{}_\nu=\delta^\mu{}_\nu-\big(\sqrt{g^{-1}f}\,\big)^\mu{}_\nu$, with the matrix square root
that reduces to $\delta^\mu{}_\nu$ when $g_{\mu\nu}=f_{\mu\nu}$, $e_n(\mathcal K)$ is the $n$-th elementary
symmetric polynomial of the eigenvalues of $\mathcal K$, and
\[f_{\mu\nu}=\eta_{ab}\,\partial_\mu\phi^a\,\partial_\nu\phi^b .\]
Set $g_{\mu\nu}=\eta_{\mu\nu}+h_{\mu\nu}$ and $\phi^a=x^a-\eta^{ab}\partial_b\pi$.

Find all terms of the Lagrangian density that are quadratic in $h_{\mu\nu}$ and cubic in $\pi$,
as an algebraic expression in $h_{\mu\nu}$, $\Pi_{\mu\nu}\equiv\partial_\mu\partial_\nu\pi$ and the
parameters of the action, with indices raised by $\eta^{\mu\nu}$.
\end{quote}

\section{Scores without the time limit}\label{app:no-timeouts}

\begin{figure}[tbp]
\centering
\includegraphics[width=0.84\linewidth]{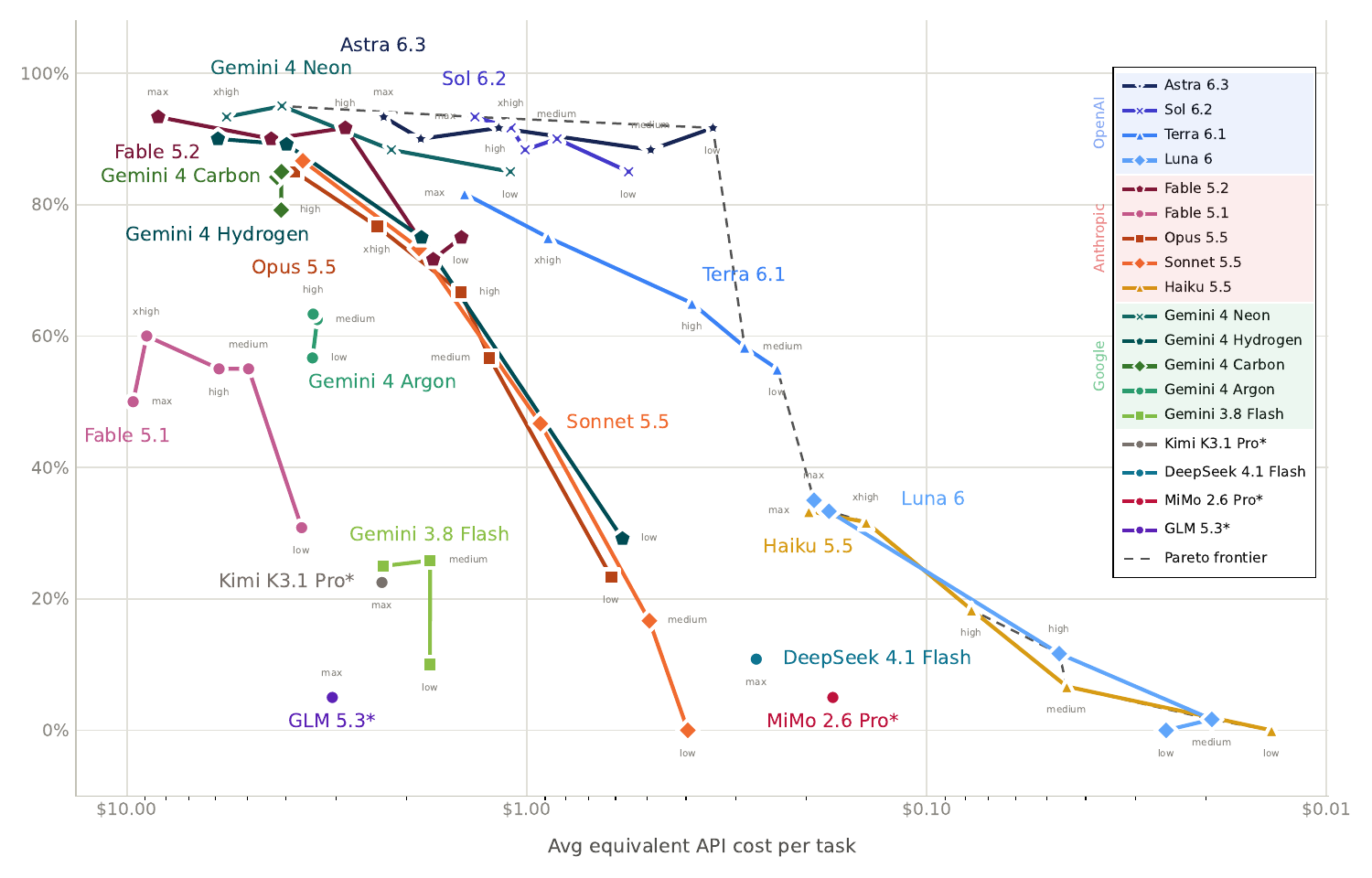}\\[0.6em]
\includegraphics[width=0.84\linewidth]{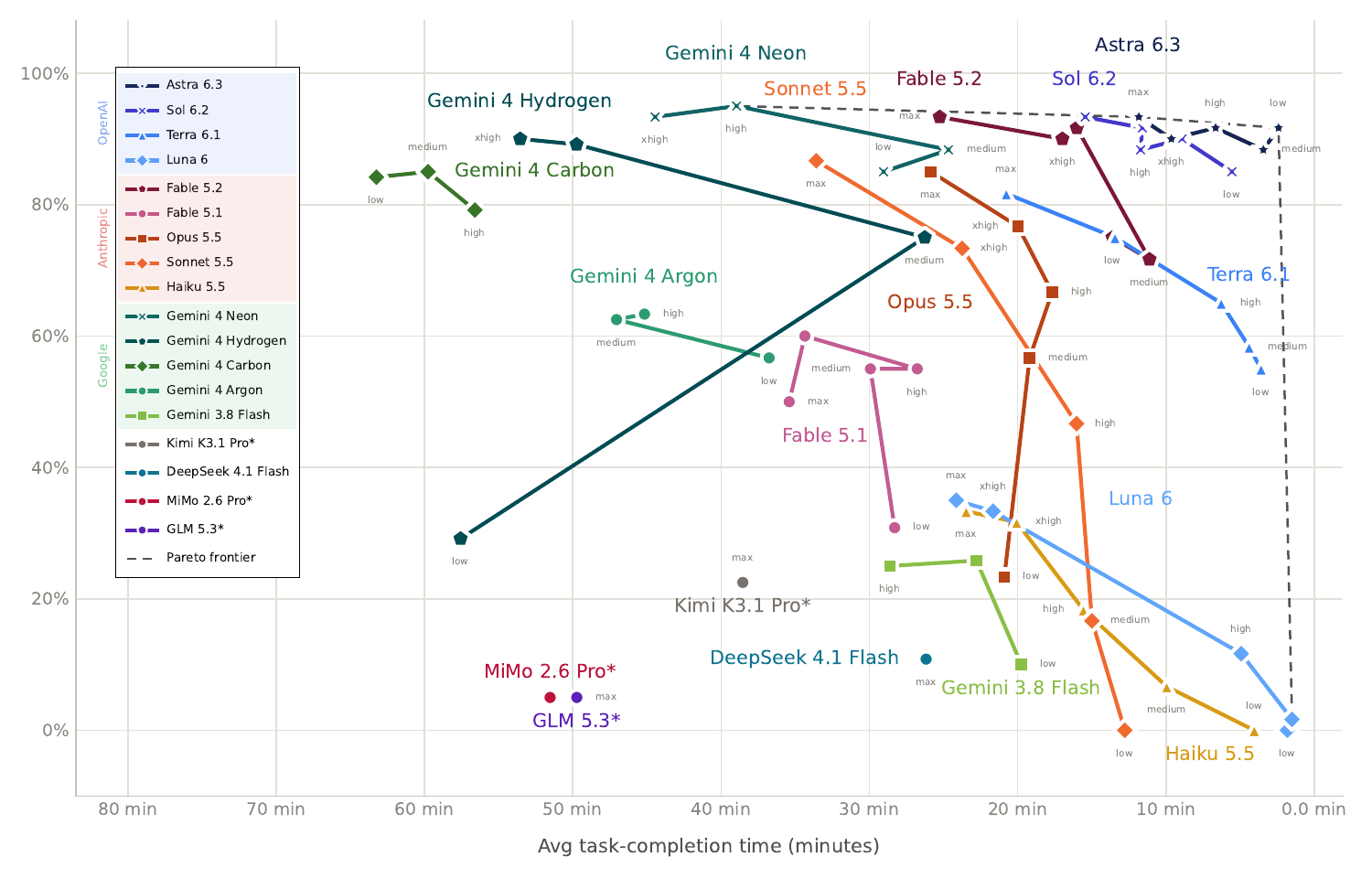}
\caption{
Here we show the same as in figs.~\ref{fig:leaderboard-cost} and~\ref{fig:leaderboard-time}, but with the following modification: 
Attempts that reached the 1-hour time limit without a passing answer are removed. Tasks with only timed-out attempts still score zero for that task/model combination. 
Outside the Google models such timeouts are rare -- 11 of 300 attempts for Fable 5.1 and a handful for DeepSeek V4.1 Flash and Kimi K3.1 Pro -- except for MiMo-V2.6-Pro and GLM 5.3, which time out on most tasks. For the Gemini models we additionally have runs with a longer, three-hour limit. Including these reduces the number of timed-out attempts by 78\% for Gemini 4 Hydrogen, 84\% for Carbon, 44\% for Neon and 27\% for Argon.
}
\label{fig:leaderboard-no-timeouts}
\end{figure}

In this appendix we collect results for the scores in \xActBench{} when timed out runs are removed, as already discussed in section \ref{sec:lessons}.
Comparing fig.~\ref{fig:leaderboard-no-timeouts} with figs.~\ref{fig:leaderboard-cost} and~\ref{fig:leaderboard-time}, the OpenAI and Anthropic configurations barely move, since they rarely reach the time limit (Fable 5.2 and Astra 6.3 never do, so their scores are unchanged). The Google models, on the other hand, clearly improve their score with longer time limits -- most strongly Gemini 4 Hydrogen, whose high and xhigh effort settings improve from $62\%$ and $52\%$ to about $90\%$, and Gemini 4 Carbon, which improves from $60$--$67\%$ to $79$--$85\%$, while Gemini 4 Neon at high effort reaches $95\%$ and so joins the Pareto frontier. Without the 1 hour time limit, these configurations unsurprisingly also take longer on average and their average cost per task likewise rises (by at most about \$2). MiMo-V2.6-Pro and GLM 5.3 still score $5\%$, since almost all of their attempts time out, so removing these only changes their average time and cost.

\section{Model efficiency and token use}\label{app:tokens}

\begin{figure}[!htb]
\centering
\includegraphics[width=\linewidth]{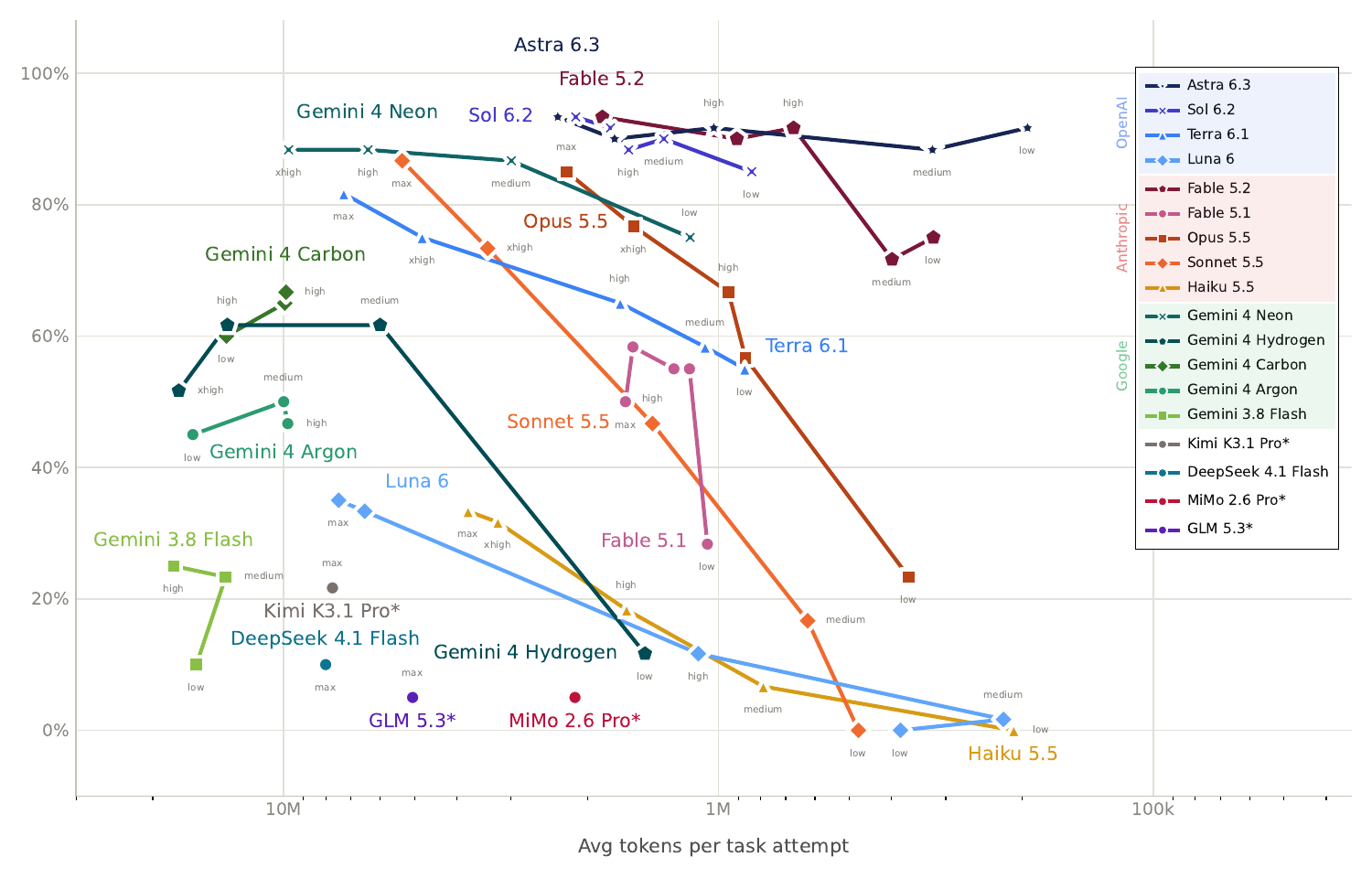}
\caption{\xActBench{} score versus the average number of tokens used per task attempt (input plus output tokens, as in table~\ref{tab:tested-llms}), for the same configurations as in e.g. fig.~\ref{fig:leaderboard-cost}. As for the cost axis there, the token axis is logarithmic and inverted, so more token-efficient configurations lie further to the right. Token use varies by about two orders of magnitude, from about 0.2 million tokens per attempt for Astra 6.3 at low effort, which nevertheless scores $92\%$, to almost 18 million for Gemini 3.8 Flash at high effort. OpenAI models and Fable 5.2 reach the top scores with the fewest tokens, while most Gemini configurations are less token-efficient on average.}
\label{fig:leaderboard-tokens}
\end{figure}

In this appendix we show how the \xActBench{} score of each configuration relates to the number of tokens it uses, complementing the comparisons with cost and time in figs.~\ref{fig:leaderboard-cost} and~\ref{fig:leaderboard-time}. 
Token counts separate how much work a model does from how expensive that work is and are a useful proxy for understanding the reasoning efficiency of a model: the API-equivalent cost of a run is set by its token use and the providers' per-token prices, which differ enormously (by about two orders of magnitude) between models, while the time taken also depends on how fast a provider serves its model. Fable 5.2 at max effort e.g. uses fewer tokens per attempt than Gemini 4 Neon at medium effort (about 1.9 vs.\ 3.0 million), but costs almost four times as much per task (\$8.35 vs.\ \$2.18). Within a model, token use mostly grows with effort, so the lines in fig.~\ref{fig:leaderboard-tokens} largely follow those of fig.~\ref{fig:leaderboard-cost} -- Astra 6.3 e.g. uses about twelve times as many tokens at max as at low effort. Gemini 4 Argon and Carbon are exceptions, using more tokens at low effort than at high effort, suggesting the previous generation of Google/Gemini models struggled with reasoning efficiency more generally. Note that token counts are not strictly comparable across providers, since each uses its own tokenizer.

\bibliographystyle{utphys}
\bibliography{xAct_bench}
\end{document}